\documentclass[reprint,aps,prl,longbibliography,superscriptaddress]{revtex4-2}

\usepackage{amsmath,amssymb,amsfonts,bm}
\usepackage{braket}
\usepackage{graphicx}
\usepackage{booktabs}
\usepackage{array}
\usepackage{tabularx}
\usepackage{microtype}
\usepackage[table]{xcolor}
\usepackage{enumitem}
\usepackage{amsthm}
\usepackage[colorlinks=true,citecolor=blue,linkcolor=magenta]{hyperref}

\newtheorem{theorem}{Theorem}

\newcommand{\R}{\mathbb R}
\newcommand{\id}{\mathbb I}

\makeatletter
\newcommand{\balancecolsandclearpage}{%
  \close@column@grid
  \clearpage
  \twocolumngrid
}
\makeatother

\begin{document}

\title{Particle-based partial transpose and negativity for indistinguishable particles}

\author{Federico Petrovich}
\affiliation{Information Sciences, Los Alamos National Laboratory, Los Alamos, New Mexico 87545, USA}
\author{R. Rossignoli}
\affiliation{Instituto de F\'isica La Plata, CONICET, and Depto.\ de F\'isica, Facultad de Ciencias Exactas, Universidad Nacional de La Plata, C.C. 67, La Plata (1900), Argentina}
\affiliation{Comisi\'on de Investigaciones Cient\'ificas (CIC), La Plata (1900), Argentina}
\author{M. Cerezo}
\affiliation{Information Sciences, Los Alamos National Laboratory, Los Alamos, New Mexico 87545, USA}

\begin{abstract}
We introduce a particle-based negativity for indistinguishable bosons and fermions that certifies correlations beyond convex mixtures of condensates or Slater determinants directly from few-body reduced density matrices (RDMs). We establish bounds on the negativity that account for particle statistics and the particle number of the parent many-body state. For pure states, we relate the full particle negativity to the R\'enyi-$1/2$ entropy of the corresponding RDM, proving that both are uniquely minimized by condensates and Slater determinants, respectively. The entropy result extends to all R\'enyi orders $0\leq\alpha\leq1/2$. We further prove strong monotonicity under particle-number-preserving passive fermionic linear optics and characterize the occupation and coherent pair-transfer contributions to the two-body negativity of paired states.
\end{abstract}

\maketitle

{\it Introduction}. Characterizing quantum correlations in systems of indistinguishable particles is central to understanding collective phenomena, quantum criticality and the resources underlying quantum information processing \cite{PCR.22,DGR.18,DRCG.19,GDPRC.26}. For bosons and fermions, such correlations can be characterized relative to condensates and Slater determinants (SDs), respectively. While identifying deviations from these reference states is relatively straightforward for pure states, the problem becomes considerably more challenging for mixed states, where correlations can arise from statistical mixtures of condensates or SDs. Of particular interest is thus the development of criteria that certify when a state lies outside the convex hull of these reference states using only experimentally accessible few-body correlations, without requiring full state reconstruction or convex-roof constructions.

For distinguishable bipartite systems, the negativity provides a computable measure of quantum entanglement in pure and mixed states through the partial transpose \cite{P.96,VW.02}. Extending this construction to indistinguishable particles is nontrivial due to the absence of a canonical tensor-product decomposition into individually addressable constituents. This has led to complementary approaches based on mode entanglement \cite{SC.01,ES.02,WV.03,BFFM.20,BFM.12,EZ.15,SSR.17,SH.19} and particle correlations \cite{HZS.07,ZHS.08,HZS.09,GDR.21,CRDGP.24}. The latter are naturally encoded in reduced density matrices (RDMs), whose spectral properties have been instrumental in characterizing many-body entanglement, fermionic resource theories and pair condensation \cite{CLR.16,R.18,GDR.20,PR.25}. However, computable particle-based correlation measures applicable to mixed states remain comparatively scarce \cite{IV.13,IDV.14}.

In this work we introduce a basis-independent particle negativity associated with arbitrary $L,M-L$ bipartitions of the $M$-body RDM, extending the construction of Ref.~\cite{IV.13}. We derive bounds on the negativity that enable the certification of correlations beyond convex mixtures of condensates or SDs directly from few-body RDMs. Furthermore, we establish how particle statistics and the particle number of the parent state constrain the negativity of its RDMs, proving that particle reduction precludes saturation of the upper bounds for nontrivial single-particle spaces. For pure states, we relate the full particle negativity across arbitrary particle bipartitions to the R\'enyi-$1/2$ entropy of the corresponding RDM, proving that both are uniquely minimized by condensates and SDs, respectively. This entropy-minimizing property extends to all R\'enyi orders $0\leq\alpha\leq1/2$ \cite{CLR.16,R.18,V.26}. We further establish strong monotonicity of the fermionic negativity under passive fermionic linear optics preserving particle number, extending the one-body results of Ref.~\cite{GDR.20}. Finally, we investigate the experimentally accessible two-body negativity, overcoming the basis dependence of the construction in Ref.~\cite{GCR.26} and identifying the distinct contributions of occupation correlations and coherent pair transfer in paired states.

{\it Formalism}. We start from a single particle (sp) space $\cal H$ of finite dimension $n$ and a set of particle creation and annihilation operators $c^\dag_i$, $c_i$,  $i=1,\ldots,n$, satisfying $[c_i,c_j]_{\mp}=[c^\dag_i,c^\dag_j]_{\mp}=0$ and $[c_i,c^\dag_j]_{\mp}=\delta_{ij}$, with $[a,b]_{\mp}=ab\mp ba$, where here and throughout this work, the upper (lower) sign corresponds to bosons (fermions). Thus, we define the $M$-particle creation operators 
\begin{equation} C^{(M)\dag}_{\bm\alpha}=\frac{c^{\dag m_1}_1}{\sqrt{m_1!}}\frac{c^{\dag m_2}_2}{\sqrt{m_2!}}\ldots \frac{c^{\dag m_n}_n}{\sqrt{m_n!}}\,,\;\;\;\sum_{i=1}^n m_i=M\,,
\label{Cm}    
\end{equation}
where $\bm{\alpha}=(m_1,\ldots,m_n)$ and $m_i=0,1,2,\ldots$ ($m_i=0,1$) for bosons (fermions). When applied to the vacuum, they create normalized orthogonal $M$-particle states having  $m_i$ particles in sp state $i$ and they span the full $M$-particle Fock space ${\cal F}_M$ associated with ${\cal H}$, for $M\geq 0$ (and $M\leq n$ for fermions). Thus, for $D^M(n)=\dim {\cal F}_M$ we have  
\begin{eqnarray}
D_B^M(n) = \binom{n+M-1}{M}, \quad D^M_F(n) = \binom{n}{M}
\label{dimD}
\end{eqnarray}    
for bosons and fermions respectively. Moreover, they satisfy \cite{CRDGP.24} $\sum_{\bm \alpha}C^{(M)\dag}_{\bm \alpha} C^{(M)}_{\bm\alpha}=\binom{\hat{N}}{M}$, where $\hat{N}=\sum_{i} n_i$ ($n_i = c_i^\dag c_i$) is the particle number operator and the sum over $\bm\alpha$ runs over all the $D^M$ possible occupations $(m_1,\ldots,m_n)$ in the operators \eqref{Cm}.

An arbitrary normalized pure state $|\Psi\rangle$ of $N$ identical particles (bosons or fermions) can then be written as 
\begin{subequations}
\begin{eqnarray}
|\Psi_N\rangle&=&\tfrac{1}{N!}\sum_{i_1,\ldots,i_N}\Gamma_{i_1\ldots i_N}c^\dag_{i_1}\ldots c^\dag_{i_N}|0\rangle\label{st1}\\
&=&\sum_{\bm\alpha} {\Gamma}^{(N)}_{\bm\alpha} C^{(N)\dag}_{\bm\alpha} |0\rangle\,,\label{st2}
\end{eqnarray}
\label{stN}
\end{subequations}
$\!\!$where $\Gamma_{i_1,\ldots,i_N}$ is a fully symmetric (antisymmetric) tensor for bosons (fermions) and the sum in \eqref{st1} runs over all $n$ sp states, whereas that in \eqref{st2} over all distinct $D^N$ operators  \eqref{Cm}, with ${\Gamma}^{(N)}_{\bm\alpha} = \Gamma_{i_1\ldots i_N}/\sqrt{m_1!\cdots m_n!}$. Here $|\Gamma_{\bm\alpha}^{(N)}|^2$ is the probability of finding the $N$ particle state $C^{(N)\dag}_{\bm{\alpha}}|0\rangle$ ``occupied'' in $|\Psi_N\rangle$, with $\langle\Psi_N|\Psi_N\rangle=\sum_{\bm \alpha} |{\Gamma}^{(N)}_{\bm \alpha}|^2=\tfrac{1}{N!}\sum_{i_1,\ldots,i_N}|\Gamma_{i_1\ldots i_N}|^2=1$. 

Finally, an arbitrary $N$ identical particles mixed state, can be represented by a density operator
\begin{equation}
\hat{\rho}_N = \sum_k p_k |\Psi^k_N\rangle \langle \Psi^k_N|, \quad 0\leq p_k \leq 1,
\label{stmix}
\end{equation}
where each $|\Psi^k_N\rangle$ has the form \eqref{stN} and $\sum_k p_k = 1$.

{\it The $M$-RDM and its partial transpose}. For a given $N$-particle state represented by a density operator $\hat{\rho}$, the $M$-RDM \cite{CRDGP.24} is given by the $D^M \times D^M$ positive semidefinite unit-trace matrix of elements 
\begin{eqnarray}
\rho^{(M)}_{{\bm\alpha}, {\bm\alpha}'}&:=& \binom{N}{M}^{-1} \langle C^{(M)\dag}_{\bm\alpha'}C^{(M)}_{\bm\alpha}\rangle_{\hat{\rho}},
\label{M}
\end{eqnarray}
with $\langle \cdots\rangle_\rho = {\rm Tr}(\hat{\rho} \cdots)$. For $0\leq L \leq M$, we can also define the equivalent $D^L D^{M-L} \times D^L D^{M-L}$ positive semidefinite unit-trace matrix of coefficients
\begin{eqnarray}
\rho^{(L,M-L)}_{{\bm\mu} {\bm\nu}, {\bm\mu}' {\bm\nu}'} := \tfrac{1}{\alpha_{LM}} \langle C^{(L)\dag}_{\bm\mu'} C^{(M-L)\dag}_{\bm\nu'}   C^{(M-L)}_{\bm\nu} C^{(L)}_{\bm\mu} \rangle_{\hat{\rho}},
\label{Mbis}
\end{eqnarray}
with $\alpha_{LM} =  \binom{N}{M} \binom{M}{L}$, having the same nonzero matrix elements as \eqref{M} up to the corresponding combinatorial rescaling, and the same spectrum except for additional zero eigenvalues. 

Since the $L$- and $(M-L)$-particle sectors are interchangeable, we henceforth restrict to $1\leq L\leq \lfloor M/2\rfloor$ and define the $L$-partial transpose of the $M$ body DM as usual: $\rho^{(L,M-L)T_p}_{{\bm\mu} {\bm\nu}, {\bm\mu}' {\bm\nu}'} =  \rho^{(L,M-L)}_{{\bm\mu} {\bm\nu'}, {\bm\mu}' {\bm\nu}}$. It is Hermitian, has unit trace, and is basis independent under arbitrary ``collective'' unitary transformations (see Supplemental Material).

{\it The negativity}. Starting from the M-RDM partial transpose, we define the $L,M-L$ negativity as usual
\begin{equation}
\mathcal{N}^{L,M-L}({\hat{\rho}}_N) = \tfrac{1}{2} (\|\bm \rho^{(L,M-L)T_p} \|_1 - 1),
\label{neg}
\end{equation}
with $\|{\bf A}\|_1 = {\rm Tr}(\sqrt{{\bf A}^\dag {\bf A}})$, being, as always, a positive convex function. The $M=N$, $L=1$ case corresponds to the particle-based negativity considered in Ref.~\cite{IV.13}.

As a first result, it is proved in the Supplemental Material that, for $M\leq N$, the partial-transpose trace norm of any bosonic (fermionic) $N$-particle state satisfies
\begin{equation}
\!d^{L,M\!-\!L}(n) \leq \|\bm \rho^{(L,M\!-\!L)T_p}\|_1 \leq \begin{cases} D_B^L(n)\\ D_F^L(n\!-\!N\!+\!M) \end{cases}\!\!,
\label{boundnorm1}
\end{equation}
for bosons and fermions respectively, where $D_{B(F)}^L(n)$ is given in \eqref{dimD} and
\begin{equation}
d_B^{L,M-L}(n)=1, \quad d_F^{L,M-L}(n)=\frac{\binom{(n+M)/2}{L}}{\binom{(n-M)/2+L}{L}},
\end{equation}
with the binomial coefficients understood in the generalized sense when their upper arguments are noninteger. The lower bounds in Eq.~\eqref{boundnorm1} are attainable for arbitrary $M\leq N$: examples of states attaining them are condensates in the bosonic case and states having a maximally mixed $M$-RDM, ${\bm\rho}_F^{(M)}=\mathbb{I}_{\mathcal F_M}/D_F^M(n)$, in the fermionic case. Whether the fermionic lower bound can also be saturated within the restricted set of pure $N$-particle states is a separate $N$-representability problem. In contrast, for $M=N$, the upper bounds are saturated by pure states whose $L$-RDM is maximally mixed in the corresponding $L$-particle space, ${\bm\rho}^{(L)}=\id_{\mathcal F_L}/D_{B(F)}^L(n)$, which occurs only for suitable values of $N,L,n$. For $M<N$ and $n>1$, both upper bounds are strict. Thus, we can state: \\
\begin{theorem}[Negativity bounds]
\label{thm1} For $1\leq L\leq\lfloor M/2\rfloor$ and $M\leq N$, the $(L,M-L)$ negativity of any bosonic (fermionic) $N$-particle state $\hat\rho_N$ occupying $n$ modes satisfies
\begin{subequations}
\begin{eqnarray}
1 &\!\!\leq\!\!& 2{\cal N}_B^{L,M-L}(\hat\rho_N)\!+\!1 \!\leq\! D_B^L(n),\\
d_F^{L,M\!-\!L}(n) &\!\!\leq\!\!& 2{\cal N}_F^{L,M-L}(\hat\rho_N)\!+\!1 \!\leq\! D_F^L(n\!-\!N\!+\!M). \;\;\;\;\;\;
\end{eqnarray}
\label{negbounds}
\end{subequations}
\!\!The lower bounds are attainable for any $M\leq N$, while the upper bounds are attainable only for $M=N$ and suitable values of $N,L,n$, or for $n=1$.
\end{theorem}

As a second result, we now consider the uncorrelated reference states, i.e., the boson condensates $|\Psi_N^{\rm cond}\rangle=\tfrac{1}{\sqrt N!} (a^\dag)^N |0\rangle$ and the 
SDs $|\Psi_N^{\rm SD}\rangle= a_1^\dag \cdots a_N^\dag |0\rangle$. In the first case, the $M$-RDM is itself a pure $M$-boson condensate, while in the second one, it is maximally mixed in the space generated by its $N$ occupied sp states, implying
\begin{subequations}
\begin{eqnarray}
{\cal N}_B^{L,M-L}(|\Psi_N^{\rm cond}\rangle) &=& 0, \\
{\cal N}_F^{L,M-L}(|\Psi_N^{\rm SD}\rangle) &=& \tfrac{d_{F}^{L,M-L}(N)-1}{2}.
\end{eqnarray} 
\label{negconsd}
\end{subequations}
Thus, by convexity, any mixture of condensates has vanishing negativity, whereas any mixture of SDs satisfies
\begin{equation}
d_{F}^{L,M-L}(n) \leq 2{\cal N}^{L,M-L}(\hat\rho_N^{\rm SD}) \!+\! 1
\leq d_{F}^{L,M-L}(N). 
\end{equation}
Consequently, ${\cal N}^{L,M-L}(\hat \rho_N)>0$ for bosons and $2{\cal N}^{L,M-L}(\hat \rho_N)+1>d_F^{L,M-L}(N)$ for fermions provide sufficient conditions for the state not to be expressible as a mixture of condensates or SDs, respectively.

{\it The case $M=N$}. For $M=N$, the partial transpose admits a simple spectral characterization in terms of the $L$-body RDM (see Supplemental Material). We can state: \\
\begin{theorem}[Pure-state negativity]
\label{thm2} For a pure $N$-particle state, the $L$-partial transpose of the $N$ body DM has non-zero eigenvalues $\{p^{(L)}_\mu,\pm \sqrt{p_\mu^{(L)} p_{\mu'}^{(L)}}\}$ for $\mu < \mu'$, with $p^{(L)}_\mu$ the eigenvalues of the $L$-RDM. Thus, the negativity \eqref{neg} is given by
\begin{equation}
\mathcal{N}^{L,N-L} (|\Psi_N\rangle) \!=\! \tfrac{1}{2} \left(\| {\bm \rho}^{(L)}\|_{1/2} - 1 \right), 
\label{negpur}
\end{equation}
where $\| {\bm \rho}^{(L)}\|_{1/2} = \left( {\rm Tr}\sqrt{{\bm \rho}^{(L)}} \right)^2 = e^{S_{1/2}(\bm \rho^{(L)})}$, with $S_{1/2}(\bm \rho)$ the R\'enyi-$1/2$ entropy.
\end{theorem}

In the bosonic case, it follows from Eq. \eqref{negpur} that ${\cal N}^{(L,N-L)}(|\Psi_N\rangle)=0$ iff the $L$-RDM has rank one, and then the minimum of Eq. \eqref{negpur} over pure $N$-particle states is attained uniquely by condensates. For fermions, the minimum of Eq. \eqref{negpur} over pure $N$-particle states is attained uniquely by SDs, as shown in the Supplemental Material. Thus, we can state: \\
\begin{theorem}[Minimum pure-state negativity]
\label{thm3} 
For an arbitrary pure $N$-particle state,
\begin{subequations}
\begin{eqnarray}
1 &\leq& 2\mathcal{N}_B^{L,N-L}(|\Psi_N\rangle) \!+\! 1 \leq D_{B}^L(n), \\
\binom{N}{L} \!\!&\leq &\!\! 2\mathcal{N}_F^{L,N-L}(|\Psi_N\rangle) \!+\! 1 \leq D_{F}^L(n), \label{negmin} 
\end{eqnarray}    
\end{subequations}
where the lower bound is saturated iff $|\Psi_N\rangle$ is a condensate or a SD, for bosons and fermions respectively. 
\end{theorem} 

Notice that Eq.~\eqref{negmin} establishes the conjectured entropy-minimizing property of SDs \cite{CLR.16,R.18,V.26} for the R\'enyi-$1/2$ entropy of arbitrary fermionic $L$-RDMs of pure states, and hence also for all R\'enyi orders $0 \leq \alpha\leq 1/2$.

Furthermore, the fermionic negativity also satisfies a
monotonicity property under passive fermionic linear
optics (PFLO) operations \cite{GDR.20,GDPRC.26}. These comprise passive sp unitary transformations, the addition of SD ancillas, discarding of modes, classical conditioning and
generalized occupation measurements associated with a given sp
mode $i$, described by Kraus operators
\begin{equation}
M_r^{(i)}=\alpha_r n_i+
\beta_r (1-n_i),
\label{PFLOK}
\end{equation}
with $\sum_r|\alpha_r|^2=\sum_r|\beta_r|^2=1$,
ensuring the completeness relation
$\sum_r M_r^{(i)\dagger}M_r^{(i)}=\mathbb I$.
For $L=1$, monotonicity under occupation measurements follows from the one-body majorization relation of Ref.~\cite{GDR.20}. We now extend this result to arbitrary particle bipartitions, as proved in the
Supplemental Material:\\
\begin{theorem}[Monotonicity under PFLO]
\label{thm4} 
For any pure $N$-fermion state $|\Psi_N\rangle$ and any PFLO protocol preserving $N$, the refined conditional output states $|\Psi_N^r\rangle$ with probabilities $p_r$ satisfy, for $1\leq L\leq\lfloor N/2\rfloor$,
\begin{equation}
\sum_r p_r {\cal N}_F^{L,N-L}(|\Psi_N^r\rangle)
\leq {\cal N}_F^{L,N-L}(|\Psi_N\rangle).
\label{negPFLO}
\end{equation}
For protocols allowing changes in particle number,
the same inequality holds for the negativity relative
to its minimum in Eq.~\eqref{negmin}, restricting the
sum to $N$-particle outputs with their original
probabilities $p_r$.
\end{theorem}

Remarkably, although the one-body majorization relation
of Ref.~\cite{GDR.20} does not generally extend to
higher-order RDMs, the particular spectral dependence
of the negativity on ${\bm\rho}^{(L)}$, through
$\operatorname{Tr}\sqrt{{\bm\rho}^{(L)}}$, allows its
monotonicity to extend to arbitrary particle
bipartitions. In contrast, the analogous monotonicity fails for
bosons, as occupation measurements can transform
condensates into states with nonzero negativity.

{\it The case $M=2$}. For mixed states, the $L,N-L$ negativity requires knowledge of the full $N$-body density matrix, which can be computationally expensive. Thus, we now consider the $M=2$ case, implying $L=1$. Eq. \eqref{negbounds} leads to
\begin{equation}
0 \leq {\cal N}^{1,1}_B(\hat\rho_N) \leq \tfrac{n-1}{2}, \quad
\tfrac{1}{n} \leq {\cal N}^{1,1}_F(\hat\rho_N) \leq \tfrac{n-N+1}{2},
\label{bound11F}
\end{equation}
whereas Eq. \eqref{negconsd} yields
\begin{equation}
{\cal N}_B^{1,1}(|\Psi_N^{\rm cond}\rangle) = 0, \quad {\cal N}_F^{1,1}(|\Psi_N^{\rm SD}\rangle) = \tfrac{1}{N}.
\label{negconsd2}
\end{equation}
Thus, while the condensate still saturates the bosonic lower bound, for $N\geq3$ the SD value is in general larger than the fermionic lower bound. This bound is saturated iff ${\bm\rho}^{(1)}=\id_n/n$ and the remaining eigenvalues of ${\bm \rho}^{(1,1)T_p}$ are non-negative (see Supplemental Material), which is fulfilled, in particular, by states with maximally mixed $2$-RDM, ${\bm \rho}^{(2)}=\id_{\mathcal F_2}/D_F^2$. 

It is also useful to clarify how this construction connects with the partial transpose for distinguishable subsystems. As shown in the Appendix, when the sp space is decomposed into orthogonal subspaces with fixed particle numbers, ${\bm \rho}^{(1,1)T_p}$ acquires a block structure in which the inter-subspace blocks have the form of partial transposes of distinguishable bipartite states. The remaining collective block contains the genuinely indistinguishable contribution and, for product states between the subspaces, all negative eigenvalues are confined to this block.

{\it The real case}. A further simplification occurs when the two-body RDM is real in the chosen sp basis. For $\bf P$ the permutation matrix with elements $P_{ij,kl}=\delta_{il}\delta_{jk}$ satisfying $({\bf P} {\bm A})_{ij} = A_{ji}$ for $\bm A$ the vector of coefficients $A_{ij}$, it follows that ${\bf P} {\bm \rho}^{(1,1)T_p} {\bf P}= \left({\bm \rho}^{(1,1)T_p}\right)^*$,
and hence, if ${\bm \rho}^{(2)}$ is real, $[{\bm \rho}^{(1,1)T_p}, {\bf P}]=0$. In this case, the partial transpose can be decomposed into two independent blocks associated with the symmetric and antisymmetric subspaces
under the exchange $i\leftrightarrow j$,
\begin{equation}
{\bm \rho}^{(1,1)T_p} = {\bm \rho}_+^{(1,1)T_p} \oplus {\bm \rho}_-^{(1,1)T_p},
\end{equation}
with ${\bm \rho}_{\pm}^{(1,1)T_p} \in \R^{D_\pm \times D_\pm}$, $D_{\pm} = \tfrac{n (n\pm1)}{2}$, and
\begin{eqnarray}
(\rho_{\pm}^{(1,1)T_p})_{ij,kl} \!=\!
\tfrac{1}{4} [\rho_{ij,kl}^{(1,1)T_p} \!\pm\! \rho_{ji,kl}^{(1,1)T_p} \!\pm\! \rho_{ij,lk}^{(1,1)T_p} \!+\! \rho_{ji,lk}^{(1,1)T_p} ]. \;\;\;
\end{eqnarray}
Thus, the total negativity can be written as
$\mathcal{N}^{1,1}=\mathcal{N}^{1,1}_{+}
+\mathcal{N}^{1,1}_{-}$, where
\begin{equation}
\mathcal{N}^{1,1}_{\pm}(\hat\rho)=
\tfrac{1}{2}\left[
\|{\bm\rho}_{\pm}^{(1,1)T_p}\|_1
-{\rm Tr}\left({\bm\rho}_{\pm}^{(1,1)T_p}\right)
\right],
\end{equation}
with ${\rm Tr}({\bm\rho}_{\pm}^{(1,1)T_p})=\tfrac{1}{2}$
for fermions.

In the fermionic case, the antisymmetric block $\rho_-^{(1,1)T_p}$ is, up to normalization conventions, equivalent to the antisymmetrized partial transpose recently
introduced in \cite{GCR.26}. For a SD, using Wick's theorem, we have $\rho_{ij,kl}^{(1,1)T_p} = \tfrac{N}{N-1} (\rho^{(1)}_{ik} \rho^{(1)}_{lj} - \rho^{(1)}_{lk} \rho^{(1)}_{ij})$, implying ${\bm \rho}^{(1,1)T_p}_- = \tfrac{1}{2} {\bm \rho}^{(1,1)} \geq 0$ and then $\mathcal{N}^{1,1}=\mathcal{N}^{1,1}_{+}$, so that all negative eigenvalues of the partial transpose belong to the symmetric sector in agreement with \cite{GCR.26}. In the bosonic case, the antisymmetric block is also positive semidefinite for condensates.

We stress that the separate quantities ${\cal N}^{1,1}_\pm$ are invariant under real orthogonal single-particle transformations, but not under general complex unitary transformations, which in general couple the symmetric and antisymmetric sectors. Only their sum, i.e., the full negativity ${\cal N}^{1,1}$, is basis independent, thus overcoming the basis dependence of the antisymmetric-sector negativity considered in Ref.~\cite{GCR.26}.

{\it Paired states}. A particularly relevant class is formed by paired states \cite{BCS.57,Y.62,C.65,DGR.18,PR.25}, in which particles occupy conjugate sp levels $(i,\bar i)$ in pairs, described by the pair creation and annihilation operators $S_i^+=(S_i^-)^\dagger=c_i^\dagger c_{\bar{i}}^\dagger$, for all $i=1,.\ldots,d$ with $d=\lfloor n/2\rfloor$. As shown in the Appendix, their $(1,1)$ negativity admits an exact decomposition in terms of occupation correlations and coherent pair transfer. In particular, any paired state satisfies the universal bound
\begin{equation}
\frac{1}{2(N\!-\!1)} \leq
{\cal N}^{1,1}_B(\hat{\rho}_N^{\rm pair}), \quad 
\frac{1}{2(N^*\!-\!1)} \leq {\cal N}^{1,1}_F(\hat{\rho}_N^{\rm pair}), 
\label{lowbonpair}
\end{equation}
with $N^* \!\!=\!\! \min(d+1,N)$, which can be saturated.

A relevant state within this class is the uniform pair condensate
\begin{equation}
|\Psi_N^{\rm 2cond}\rangle \propto
\left(\sum_{i=1}^{d}S_i^+\right)^D|0\rangle,
\label{paircond}
\end{equation}
with $N=2D\leq 2d$ in the fermionic case. Its $(1,1)$ negativity for arbitrary $D$ and $d$ is:
\begin{subequations}
\begin{eqnarray}
{\cal N}^{1,1}_B(|\Psi_N^{\rm 2cond}\rangle) &=& \frac{2d-1}{2(N-1)} \\
{\cal N}^{1,1}_F(|\Psi_N^{\rm 2cond}\rangle) &=&
\frac{1}{2(N^*-1)} + \frac{d-(N^*-1)}{N-1}. \;\;\;\;\;\;
\end{eqnarray}  
\end{subequations}

Hence, the fermionic pair condensate saturates the lower bound in Eq. \eqref{lowbonpair} for $N/2\leq d\leq N-1$, while for $d \geq N$ its negativity increases with the number of available pair levels. For $d\geq N-1$, the lower bound is instead saturated by the same pair-condensate form restricted to any $N-1$ pair levels, i.e., by
replacing the sum over $d$ levels with a sum over $N-1$ levels.

The bosonic lower bound is saturated by the simple paired Fock state in which all $D=N/2$ pairs occupy the same conjugate pair of levels: $|\Psi^{\rm perm}_{N}\rangle = \frac{1}{D!}(S_1^+)^D|0\rangle$.

\begin{figure}[t]
\vspace{8pt}
\centering
\includegraphics[width=\columnwidth]{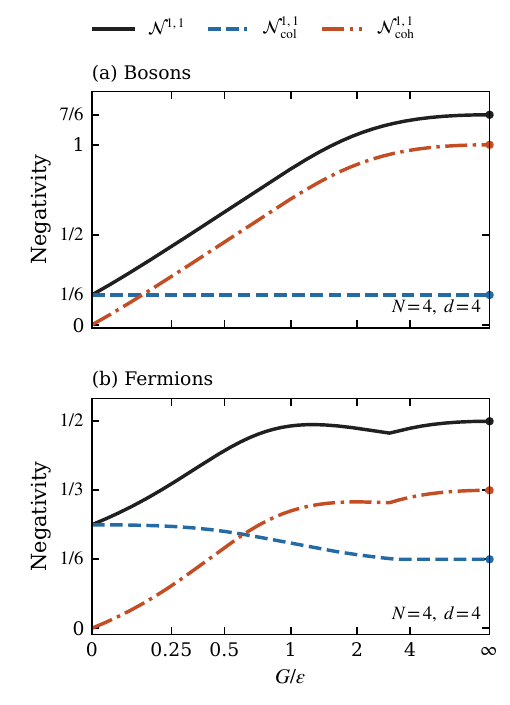}
\caption{
Ground-state $(1,1)$ negativity in the fully paired sector for (a) bosons and (b) fermions, with $N=4$, $d=4$, and $\epsilon_k=(k-1)\epsilon$. Solid black, dashed blue, and dash-dotted orange curves show the total negativity $\mathcal{N}^{1,1}$, the collective contribution $\mathcal{N}_{\mathrm{col}}^{1,1}$, and the coherent pair-transfer contribution $\mathcal{N}_{\mathrm{coh}}^{1,1}$, respectively. The horizontal coordinate is $G/(\epsilon+G)$, with tick labels indicating $G/\epsilon$; endpoint markers denote the exact strong-coupling limits. Note the different vertical scales.}
\label{fig:pairing_negativity}
\end{figure}

{\it Physical applications to pairing models}. We illustrate the previous results through the ground state, within the fully paired sector, of the finite pairing Hamiltonian \cite{R.63,DGR.18}
\begin{equation}
H=\sum_{i=1}^{d}\epsilon_i (n_i+n_{\bar{i}})
-G\sum_{i,j=1}^{d}S_i^+S_j^-,
\label{eq:pairing_hamiltonian}
\end{equation}
for both bosons and fermions. We consider $N=4$ particles in $n=8$ sp levels ($d=4$), with equally spaced energies $\epsilon_i=(i-1)\epsilon$. Figure \ref{fig:pairing_negativity} shows the $(1,1)$ negativity together with its collective contribution $\mathcal{N}_{\mathrm{col}}^{1,1}$ and coherent pair-transfer contribution
$\mathcal{N}_{\mathrm{coh}}^{1,1} =4\sum_{i<j}\mathcal{N}_{ij}^{1,1}$.

For bosons, the $G\to0^+$ ground state approaches the paired
Fock state $(S_1^+)^2|0\rangle/2!$, which saturates the
paired-state lower bound, $\mathcal{N}_B^{1,1}=1/6$. The collective contribution remains at $1/6$, while coherent
pair transfer produces a monotonic increase of the total
negativity towards $\mathcal{N}_B^{1,1}=7/6$ as $G\to\infty$, where the ground state becomes the uniform pair condensate.

For fermions, the $G=0$ ground state is the SD occupying the
two lowest pair levels, with $\mathcal{N}_F^{1,1}=1/4$. As $G$ increases, coherent pair transfer develops while the collective contribution decreases. Their sum is nonmonotonic,
displaying a local maximum followed by a shallow minimum
before approaching $\mathcal{N}_F^{1,1}=1/2$ as $G\to\infty$.
Thus, although both systems approach the uniform pair-condensate form, their negativities and their dependence
on the pairing strength differ substantially.

{\it Conclusion}. Our results connect three fundamental problems in the study of indistinguishable particles: the constraints that particle statistics impose on many-body correlations, the manipulation of these correlations under free operations, and their certification from incomplete information about the quantum state. In particular, while one-body information suffices to identify fermionic non-Gaussianity in pure states, it cannot distinguish resourceful mixed states from statistical mixtures of SDs. Higher-order RDMs can overcome this limitation, raising the question of whether the observed correlations are compatible with a free many-body state. Our bounds thus establish a connection with the quantum marginal problem, both by constraining the correlations compatible with an $N$-particle extension and by providing criteria to rule out free-state extensions. Furthermore, our monotonicity results provide a means of constraining state transformations beyond the one-body resource theory. These findings motivate a description of many-body quantum resources not only in terms of their magnitude, but also in terms of the particle orders at which they manifest themselves. Such a description is particularly relevant to quantum simulations of interacting many-body systems, where certifying the quantum resources of experimentally prepared states is a fundamental challenge.

\section*{Acknowledgements}
FP and MC were supported by the Laboratory Directed Research and Development (LDRD) program of Los Alamos National Laboratory (LANL) under project number 20260043DR.

\bibliography{biblio.bib}

\clearpage

\section{APPENDICES}

\subsection{States with fixed particle numbers in orthogonal subspaces \label{ApA}}

A further simplification arises when we decompose the single-particle Hilbert space
into $K$ orthogonal subspaces, ${\cal H}=\bigoplus_{p=1}^{K}{\cal H}_p$, and the state has a fixed number $N_p$ of particles in each of them. Thus, if the $c_{pi}^\dagger$ are the creation operators spanning ${\cal H}_p$ for $i=1,\ldots,n_p$ ($\sum_{p=1}^K n_p = n$) and $\hat N_p=\sum_{i=1}^{n_p}c_{pi}^\dagger c_{pi}$, we have $\hat N_p|\Psi_N\rangle=N_p|\Psi_N\rangle$ for $\sum_{p=1}^K N_p = N$.

These states were considered in \cite{CRDGP.24}, where it was shown that their RDMs acquire a block structure. For the 2-RDM, a matrix element can be nonzero only if the number of particles in every subspace is preserved, implying that
\begin{equation}
{\bm\rho}^{(2)} =
\bigoplus_p {\bm\rho}^{(2)}_{pp}
\oplus \bigoplus_{p<q} {\bm\rho}^{(2)}_{pq},
\label{rho2blocks}
\end{equation}
where each block corresponds to two particles in ${\cal H}_p$ for $p=q$, or one particle in each of the subspaces ${\cal H}_p$ and ${\cal H}_q$ for $p<q$. In the $(1,1)$ representation, the corresponding diagonal blocks ${\bm\rho}^{(1,1)}_{pq}$ are $n_p n_q\times n_p n_q$ matrices of coefficients
\begin{equation}
\left(\rho^{(1,1)}_{pq}\right)_{ij,i'j'} =
\tfrac{1}{N(N-1)}
\langle c_{pi'}^\dag c_{qj'}^\dag c_{qj} c_{pi}\rangle,
\end{equation}
such that ${\rm Tr}\,{\bm \rho}^{(1,1)}_{pq}
=\tfrac{N_p N_q-N_p\delta_{pq}}{N(N-1)}$. Notice that ${\bm \rho}^{(1,1)}_{pq}={\bf P}{\bm \rho}^{(1,1)}_{qp}{\bf P}^t$,
with ${\bf P}$ a permutation matrix, so that both matrices have the same spectrum.

However, it can be easily shown that the partial transpose exhibits a different block structure:
\begin{equation}
{\bm \rho}^{(1,1)T_p} = \bigoplus_{p\neq q} {\bm \rho}^{(1,1)T_p}_{pq} \oplus {\bm \rho}^{(1,1)T_p}_{\rm col},
\label{rhopt2blocks}
\end{equation}
where ${\bm \rho}^{(1,1)T_p}_{\rm col}$ is a $(\sum_p n_p^2) \times (\sum_p n_p^2)$ collective matrix involving all sites, with coefficients
\begin{equation}
\left(\rho^{(1,1)T_p}_{\rm col}\right)_{pij;qi'j'} = \frac{1}{N(N-1)}
\langle c_{qi'}^\dagger c_{pj}^\dagger
c_{qj'}c_{pi}\rangle,
\label{PTcol}
\end{equation}
such that ${\rm Tr} ({\bm \rho}^{(1,1)T_p}_{\rm col}) = \frac{\sum_p N_p(N_p-1)}{N(N-1)}$, whereas ${\bm \rho}^{(1,1)T_p}_{pq}$ is the partial transpose of the ${\bm \rho}^{(1,1)}_{pq}$.

A particularly relevant situation arises when the state itself
factorizes between the different subspaces,
\begin{equation}
|\Psi_N\rangle \propto \prod_{p=1}^{K} (A_p^\dagger)^{m_p}|0\rangle ,
\label{genprod}
\end{equation}
where $m_p$ is a positive integer such that $N_p/m_p$ is an integer, and $A_p^\dagger$ creates $N_p/m_p$ particles and has support only on $\mathcal H_p$. Introducing the normalized one-body density matrix within each subspace, $\left(\rho_p^{(1)}\right)_{ii'} =
\frac{1}{N_p} \langle c_{pi'}^\dagger c_{pi}\rangle$, the $p\neq q$ blocks of the two-body density matrix factorize as
\begin{equation}
{\bm \rho}^{(1,1)}_{pq} = \frac{N_pN_q}{N(N-1)}
{\bm \rho}_p^{(1)}\otimes {\bm \rho}_q^{(1)},
\qquad p\neq q,
\label{eq:rhopqfactor}
\end{equation}
and then, accordingly, their partial transposes are
\begin{equation}
{\bm \rho}^{(1,1)T_p}_{pq} = \frac{N_pN_q}{N(N-1)} {\bm \rho}_p^{(1)}
\otimes {\bm \rho}_q^{(1)T_p},
\qquad p\neq q.
\label{PTpqfactor}
\end{equation}
Thus, these blocks have precisely the same form as the partial transpose of a product state of two distinguishable subsystems. In particular, ${\bm \rho}^{(1,1)T_p}_{pq}\geq0$ and therefore they do not contribute to the negativity. All negative eigenvalues of the partial transpose are contained in the collective block ${\bm \rho}_{\rm col}^{(1,1)T_p}$.

\subsection{Paired states \label{Apair}}

We now consider paired states, i.e., states in which particles occupy the sp levels in pairs $(i,\bar{i})$, with $i=1,\ldots,d$ and $d=\lfloor n/2\rfloor$. Thus, for $S_i^+= (S_i^-)^\dag = c_i^\dagger c_{\bar{i}}^\dagger$, we define
\begin{equation}
|m_1,\ldots,m_d\rangle=
\prod_{i=1}^{d}
\frac{(S_i^+)^{m_i}}{m_i!}|0\rangle,
\label{ocust}
\end{equation}
where $m_i=0,1,\ldots,D$ ($m_i=0,1$) for bosons (fermions) and $D=N/2$. A general $N$-particle paired state, pure or mixed, is a state supported on the subspace spanned by the states
\begin{equation}
|\Psi^{\rm pair}_N\rangle=
\sum_{m_1,\ldots,m_d}
\Gamma^{(N)}_{m_1,\ldots,m_{d}}
|m_1,\ldots,m_d\rangle,
\label{pairst}
\end{equation}
where $\langle \Psi^{\rm pair}_N |\Psi^{\rm pair}_N\rangle=\sum_{m_1,\ldots,m_d} 
\left|\Gamma^{(N)}_{m_1,\ldots,m_d}\right|^2=1$ and $\Gamma^{(N)}_{m_1,\ldots,m_d}$ is non-zero only if $\sum_i m_i = D$.

For $S_i^z=\frac{1}{2}(n_i+n_{\bar{i}}\pm1)$, the pair operators generate the $SU(1,1)$ ($SU(2)$) algebra: $[S_i^+,S_j^-]=\mp2\delta_{ij}S_i^z$, $[S_i^z,S_j^+]=\delta_{ij}S_i^+$, $[S_i^z,S_j^-]=-\delta_{ij}S_i^-$, for bosons (fermions), respectively. In the fermionic case, each pair
$(i,\bar{i})$ therefore spans an effective spin-$1/2$ degree of freedom,
with the empty and doubly occupied configurations playing the role of
the two pseudospin states, whereas in the bosonic case the corresponding
$SU(1,1)$ representation allows an arbitrary number of pairs in each
$(i,\bar{i})$ sector. In both cases, all paired states satisfy
\begin{equation}
(n_i-n_{\bar{i}})|\Psi_N^{\rm pair}\rangle=0 \ \forall \ i=1,\ldots,d, 
\label{pairsim}
\end{equation}
which implies, in particular, that they have fixed particle numbers $N_{\cal S}=N_{\bar{\cal S}}=N/2$ in each subspace ${\cal S}={\rm span}\{|i\rangle\}$, $\bar{\cal S}={\rm span}\{|\bar{i}\rangle\}$. Therefore, the results of the Appendix can be directly applied to these states.

First, in this case, Eq. \eqref{rho2blocks} leads to
\begin{equation}
{\bm \rho}^{(2)} = {\bm \rho}^{(2)}_{{\cal S}{\cal S}} \oplus {\bm \rho}^{(2)}_{\bar{\cal S}\bar{\cal S}} \oplus {\bm \rho}^{(2)}_{{\cal S}\bar{\cal S}}.
\label{rho2blockpair}
\end{equation}
Then, the additional symmetries \eqref{pairsim} further refine this
block structure, as discussed in Ref. \cite{CRDGP.24}. On the one hand,
the blocks ${\bm \rho}^{(2)}_{{\cal S}{\cal S}}={\bm \rho}^{(2)}_{\bar{\cal S}\bar{\cal S}}$ become diagonal and identical in the standard two-particle basis. Their diagonal elements are $\left({\rho}^{(2)}_{{\cal S}{\cal S}}\right)_{ij,ij} =  \binom{N}{2}^{-1} \frac{\rho^{nn}_{ij}-\rho_{ij}^n}{1+\delta_{ij}}$, where
\begin{eqnarray}
\rho_{ij}^n &=& \langle n_i \rangle \delta_{ij} \\
\rho^{nn}_{ij} &=& \langle n_i n_j \rangle.
\end{eqnarray}
On the other hand, the mixed block is instead
further decomposed as
\begin{equation}
{\bm \rho}^{(2)}_{{\cal S}\bar{\cal S}}
= {\bm \rho}^{(2)}_{d} \oplus {\bm \rho}^{(2)}_{c},
\end{equation}
where ${\bm \rho}^{(2)}_{d}$ is diagonal, with elements $\left(\rho_d^{(2)}\right)_{i\bar{j},i \bar{j}} = \binom{N}{2}^{-1} \rho^{nn}_{ij}$ as before, whereas ${\bm \rho}^{(2)}_{c}$ is a collective $d\times d$ block given by $\left(\rho^{(2)}_{c}\right)_{ij} = \binom{N}{2}^{-1} C_{ij}$, with
\begin{equation}
C_{ij} = \langle S_j^+S_i^-\rangle, \quad \forall \ i,j.
\end{equation}
Hence, all off-diagonal elements of the 2-RDM are confined to ${\bm \rho}^{(2)}_{c}$ and represent coherent pair transfer between the different $(i,\bar{i})$ sectors.

Regarding the partial transpose, Eq. \eqref{rhopt2blocks} first implies
the decomposition
\begin{equation}
{\bm \rho}^{(1,1)T_p} = {\bm \rho}^{(1,1)T_p}_{{\cal S}\bar{\cal S}} \oplus {\bm \rho}^{(1,1)T_p}_{\bar{\cal S}{\cal S}} \oplus {\bm \rho}^{(1,1)T_p}_{\rm col}.
\label{pairTpdesc}
\end{equation}

The first two blocks can be readily diagonalized further using the additional symmetries \eqref{pairsim}. In fact, we can write
\begin{equation}
{\bm \rho}_{{\cal S}\bar{\cal S}}^{(1,1)T_p} = {\bm \rho}_{\bar{\cal S} {\cal S}}^{(1,1)T_p} =
\bigoplus_{i=1}^{d} {\bf R}_i \oplus \bigoplus_{i<j} {\bf R}_{ij},
\end{equation}
where ${\bf R}_i = \frac{C_{ii}}{N(N-1)}\geq0$ is a $1\times 1$ positive block, not contributing to the negativity, and each ${\bf R}_{ij}$ is a $2 \times 2$ block given by
\begin{equation}
{\bf R}_{ij} = \tfrac{1}{2} \binom{N}{2}^{-1}
\begin{pmatrix}
\rho^{nn}_{ij} & C_{ij}\\
C_{ji} & \rho^{nn}_{ij}
\end{pmatrix}, \quad i<j.
\end{equation}
Its eigenvalues are given by $r_{ij}^{\pm} = \tfrac{1}{2} \binom{N}{2}^{-1} (\rho^{nn}_{ij} \pm |C_{ij}|)$, implying that associated negativity is given by
\begin{equation}
\mathcal{N}_{ij}^{1,1} = \tfrac{1}{2} \binom{N}{2}^{-1}(|C_{ij}|-\rho^{nn}_{ij})_+,
\end{equation}
where $x_+ = (|x|+x)/2$. 

Regarding the collective block of Eq. \eqref{pairTpdesc}, the additional symmetries \eqref{pairsim} decompose it as
\begin{equation}
{\bm \rho}_{\rm col}^{(1,1)T_p} = \bigoplus_{i<j}
\left({\bf R}_{ij}^{'}\oplus{\bf R}_{ij}^{\prime*}
\right) \oplus {\bf R}_{\rm col},
\label{eq}
\end{equation}
with ${\bf R}_{ij}^{'} \!=\! {\bf R}_{ij}$ (${\bm \sigma}_z {\bf R}_{ij} {\bm \sigma}_z$) for bosons (fermions), and
\begin{equation}
{\bf R}_{\rm col}= \pm \tfrac{1}{2} \binom{N}{2}^{-1}
\begin{pmatrix}
{\bm \rho}^{nn}- {\bm \rho}^{n} & {\bm \rho}^{nn} \\
{\bm \rho}^{nn} & {\bm \rho}^{nn}- {\bm \rho}^{n}
\end{pmatrix}.
\end{equation}
The blocks ${\bf R}'_{ij}$ are unitarily equivalent to ${\bf R}_{ij}$, having the same eigenvalues as ${\bf R}_{ij}$. The remaining block ${\bf R}_{\rm col}$ is further block-diagonalized by the unitary transformation ${\bf U} = \tiny \frac{1}{\sqrt{2}} \begin{pmatrix} \id & \id \\
\id & -\id \end{pmatrix}$ such that ${\bf R}_{\rm col} = {\bf U} {\bf R}'_{\rm col} {\bf U}^\dag$, with
\begin{equation}
{\bf R}'_{\rm col} = \pm \tfrac{1}{2} {\binom{N}{2}^{-1}} [(2 {\bm \rho}^{nn}- {\bm \rho}^{n})\oplus (-{\bm \rho}^{n})].
\end{equation} 
Remarkably, the contribution of the collective block to the negativity can be written in the same form for both statistics, $\mathcal{N}_{\rm col}^{1,1} = \tilde{\mathcal{N}}_{\rm col}^{1,1} + \tfrac{1}{2(N-1)}$, where
\begin{equation}
\tilde{\mathcal{N}}_{\rm col}^{1,1} = \binom{N}{2}^{-1}\operatorname{Tr}[({\bm \rho}^{nn}-\tfrac{1}{2}{\bm \rho}^{n})_{-}],
\label{D16}
\end{equation}
and ${\bf A}_- = (|{\bf A}|-{\bf A})/2$, with $|{\bf A}| = \sqrt{\bf A^2}$.

Collecting all contributions, the $(1,1)$ negativity of an arbitrary
paired state can be written as
\begin{equation}
\mathcal{N}^{1,1}(\hat{\rho}_N^{\rm pair}) = \tfrac{1}{2(N-1)} + \tilde{\mathcal{N}}_{\rm col}^{1,1} + 4 \sum_{i<j} \mathcal{N}_{ij}^{1,1},
\label{negpairtot}
\end{equation}
satisfying $\mathcal{N}^{(1,1)}(\hat{\rho}_N^{\rm pair}) \geq \frac{1}{2(N-1)}$ for any paired states. For fermions, this bound can be further combined with the general
lower bound \eqref{bound11F}, implying \eqref{lowbonpair}.

\clearpage
\section*{SUPPLEMENTAL MATERIAL}

\setcounter{equation}{0}
\renewcommand{\theequation}{S\arabic{equation}}
\renewcommand{\theHequation}{S\arabic{equation}}

Throughout this Supplemental Material, equations numbered with the prefix S refer to this document, while all other equation numbers refer to the main text.

\subsection{Basis independence of the partial transpose}

We now prove that the partial-transpose matrix transforms unitarily under arbitrary collective transformations of the $L$- and $(M-L)$-particle sectors, and therefore has a basis-independent spectrum.

Let us consider the ``collective'' unitary transformation
\begin{subequations}
\begin{eqnarray}
A_{\mu}^{(L)\dag} &=& \sum_{{\bm \mu}'} U^{(L)}_{{\bm\mu}' \mu} C^{(L)\dag}_{{\bm\mu}'}, \\
B_{\nu}^{(M-L)\dag} &=& \sum_{{\bm \nu}'} V^{(M-L)*}_{{\bm\nu}' \nu} C^{(M-L)\dag}_{{\bm\nu}'},
\end{eqnarray}
\label{15}
\end{subequations}
\!\!\!with ${\bf U}^{(L)}$ (${\bf V}^{(M-L)}$) unitary $D^L \!\times\! D^L$ ($D^{M-L} \!\times\! D^{M-L}$) matrices of coefficients $U^{(L)}_{\bm\alpha \mu}$ ($V^{(M-L)}_{\bm\alpha \nu}$), such that $A_{\mu'}^{(L)} A_{\mu}^{(L)\dag} |0\rangle = \delta_{\mu\mu'} |0\rangle$ and $B_{\nu'}^{(M-L)} B_{\nu}^{(M-L)\dag} |0\rangle = \delta_{\nu\nu'} |0\rangle$. Then, for ${\bf W}^{(L,M)} = {\bf U}^{(L)} \otimes {\bf V}^{(M-L)}$  we have
\begin{equation}
{\bm \rho}^{\prime(L,M-L)T_p} = {\bf W}^{(L,M) \dag} {\bm \rho}^{(L,M-L)T_p} {\bf W}^{(L,M)},  
\end{equation}
with ${\bm \rho}^{\prime(L,M-L)}$ the matrix of coefficients 
\begin{eqnarray}
\rho^{\prime(L,M-L)}_{{\mu} {\nu}, {\mu}' {\nu}'} = \tfrac{1}{\alpha_{LM}} \langle A^{(L)\dag}_{\mu'} B^{(M-L)\dag}_{\nu'} B^{(M-L)}_{\nu} A^{(L)}_{\mu} \rangle_{\hat{\rho}}.
\label{MbisA}
\end{eqnarray}
Since ${\bf W}^{(L,M)}$ is unitary, then the partial transpose is basis-independent as expected (notice that a particular case of these transformations is the sp change of basis $a^\dag_i = \sum_j U_{ji} c_j^\dag$).

\subsection{Proof of Theorem 1 \label{SupT1}}

{\it Lower bound}. We first consider the bosonic case. Since
$\bm \rho^{(L,M-L)T_p}$ is Hermitian and has unit trace,
\begin{equation}
\left\|{\bm \rho}^{(L,M-L)T_p}\right\|_1 \geq
\left|{\rm Tr}\left[{\bm \rho}^{(L,M-L)T_p}\right]\right| =1,
\end{equation}
which directly yields $d_B^{L,M-L}(n)=1$. This bound is attained, for instance, by condensates.

The fermionic case is less trivial. Consider the finite set of sp unitary transformations
\begin{equation}
 U_{\bm s, \pi} c_i^\dagger U_{\bm s, \pi}^\dag = s_i c_{\pi(i)}^\dagger,
\qquad
s_i=\pm1,
\end{equation}
where $\pi\in S_n$ and $S_n$ is the permutation group of the $n$ sp levels. Thus, starting from a certain general state \eqref{stmix}, it can be easily shown that
\begin{equation}
\frac{1}{2^n n!}
\sum_{\pi\in S_n} \sum_{\bm s \in \{\pm1\}^n}
U_{\bm s,\pi} \hat{\rho}_N U_{\bm s,\pi}^\dagger = \frac{\id_{\mathcal F_N}}{D_F^N(n)}.
\label{avst}
\end{equation}
By convexity of the trace norm and its invariance under sp unitary transformations, Eq.~\eqref{avst} implies that the partial-transpose trace norm is minimized by states having a maximally mixed $M$-RDM.

For this matrix, Eq.~\eqref{Mbis} implies that its partial transpose connects only configurations with the same occupation difference ${\bm\mu}-{\bm\nu}$. For each block, let $k$ be the number of common occupied orbitals in ${\bm\mu}$ and ${\bm\nu}$. Up to diagonal sign transformations and an overall factor $(-1)^k/[\binom{n}{M}\binom{M}{L}]$, each block corresponds to the adjacency matrix of the Kneser graph of $k$-element subsets of $n-M+2k$ orbitals. Using the known spectrum of Kneser graphs \cite{GR.01} and collecting the multiplicities over all blocks, we obtain the eigenvalues
\begin{equation}
\lambda_r=\frac{(-1)^r\binom{n-M+r}{r}}{\binom{n}{M}\binom{M}{L}},
\qquad r=0,\ldots,L,
\end{equation}
with multiplicities
\begin{equation*}
\small
g_r=\binom{n}{L\!-\!r}\binom{n}{M\!-\!L\!-\!r}
\!-\! \binom{n}{L\!-\!r\!-\!1}\binom{n}{M\!-\!L-\!r\!-\!1}, 
\end{equation*}
where binomial coefficients with negative lower arguments vanish. Summing their absolute values and applying Dixon's summation identity \cite{DLMF}, we obtain
\begin{equation}
\left\|{\bm\rho}^{(L,M-L)T_p}\right\|_1
=\sum_{r=0}^{L}g_r|\lambda_r|
=\frac{\binom{(n+M)/2}{L}}{\binom{(n-M)/2+L}{L}},
\end{equation}
which proves the fermionic lower bound in Eq.~\eqref{boundnorm1}.

For the particular case $M=2$ and $L=1$, the saturation condition can be obtained explicitly. Consider the normalized vector of coefficients
$v_{ij}=\delta_{ij}/\sqrt{n}$ satisfying
\begin{equation}
\left(\bm{\rho}^{(1,1)T_p}  \bm v\right)_{ij}
= -\frac{1}{\sqrt{n}}\rho^{(1)}_{ij},
\end{equation}
and consequently ${\bm v}^\dagger\bm{\rho}^{(1,1)T_p} {\bm v}=-\frac{1}{n}$. Therefore, $\bm{\rho}^{(1,1)T_p}$ has negative eigenvalues whose absolute values sum to at least $1/n$, recovering the fermionic lower bound in Eq. \eqref{bound11F}. Equality is possible iff $\bm v$ is an eigenvector of $\bm{\rho}^{(1,1)T_p}$ with eigenvalue $-1/n$, which occurs iff $\bm{\rho}^{(1)}=\frac{\id_n}{n}$, and all remaining eigenvalues of $\bm{\rho}^{(1,1)T_p}$ are non-negative.

{\it Upper bound}. First, for a pure $N$-particle state and $M=N$, Theorem 2 implies
\begin{equation}
\left\|\bm{\rho}^{(L,N-L)T_p}\right\|_1 = \left({\rm Tr}\sqrt{\bm\rho^{(L)}}\right)^2 \leq D^L(n),
\label{upbound}
\end{equation}
with equality iff $\bm\rho^{(L)}=\id_{\mathcal F_L}/D^L(n)$. For $M<N$, the $M$-RDM can be expressed as a convex combination of pure $M$-particle states obtained by applying $N-M$ annihilation operators to $|\Psi_N\rangle$. In the fermionic case, each such state occupies at most $n-N+M$ modes. Hence, by convexity of the trace norm and Eq.~\eqref{upbound}, the upper bounds in Theorem 1 follow for both pure and mixed states.

To prove that these bounds are strict for $M<N$ and $n>1$, it suffices to consider $N=M+1$, since the reduction can be performed successively. Choosing the natural orbital basis of $|\Psi_{M+1}\rangle$, the nonvanishing normalized conditional states $|\Psi_M^i\rangle\propto c_i|\Psi_{M+1}\rangle$ are mutually orthogonal. Hence, denoting their $(L,M-L)$ partially transposed density matrices by $\bm\rho_i^{T_p}$, we have
\begin{equation}
{\rm Tr}(\bm\rho_i^{T_p}\bm\rho_j^{T_p})=0,\quad i\neq j.
\end{equation}

Equality in the convexity inequality for the trace norm requires the existence of a common Hermitian contraction coinciding with the sign of each $\bm\rho_i^{T_p}$ on its support. Consequently,
\begin{equation}
{\rm Tr}(|\bm\rho_i^{T_p}||\bm\rho_j^{T_p}|)
={\rm Tr}(\bm\rho_i^{T_p}\bm\rho_j^{T_p})=0
\end{equation}
for $i\neq j$. Using the Schmidt decomposition of Theorem 2, this implies
\begin{equation}
{\rm Tr}(\sqrt{\bm\rho_i^{(L)}}\sqrt{\bm\rho_j^{(L)}})
{\rm Tr}(\sqrt{\bm\rho_i^{(M-L)}}\sqrt{\bm\rho_j^{(M-L)}})=0,
\end{equation}
where $\bm\rho_i^{(L)}$ and $\bm\rho_i^{(M-L)}$ are the corresponding RDMs of $|\Psi_M^i\rangle$. However, whenever $c_jc_i|\Psi_{M+1}\rangle\neq 0$, the commutation (anticommutation) relations imply that both conditional states share the same $(M-1)$-particle state upon further annihilation. Since their RDMs contain those of this common state as nonzero contributions, their supports cannot be orthogonal for any order not exceeding $M-1$, contradicting the preceding equation.

Such a pair of distinct orbitals always exists for fermions. For bosons, if no such pair exists, all nonvanishing conditional states are condensates, which cannot saturate the upper bound for $n>1$. The extension to mixed states follows directly from convexity, completing the proof.

\subsection{Proof of Theorem 2 \label{SupT2}}

We now derive the spectral form of the $L$-partial transpose for $M=N$ in terms of the $L$-body RDM, thereby proving Theorem 2.

First, we write the state \eqref{st2} in the bipartite $L$-$(N-L)$-like form
\begin{eqnarray}|\Psi_N\rangle&=&
{\textstyle\binom{N}{L}^{-1}}\sum_{\bm\mu, \bm\nu} {\Gamma}^{(L)}_{\bm\mu \bm\nu}C^{(L)\dag}_{\bm\mu} C^{(N-L)\dag}_{\bm\nu}|0\rangle\,,
\label{Psm}
\end{eqnarray}
for both bosons and fermions, where 
$\Gamma^{(L)}_{\bm\mu \bm \nu}\equiv\Gamma^{(L,N-L)}_{\bm\mu \bm\nu}=\langle 0|C^{(N-L)}_{\bm\nu} C^{(L)}_{\bm\mu}|\Psi\rangle$ is directly related to $\Gamma_{i_1,\ldots,i_N}$ in  \eqref{st1}. The singular value decomposition (SVD) of the matrix ${\bm \Gamma}^{(L)}$
\begin{equation}
\Gamma^{(L)}_{\bm\mu \bm\nu}=\sum_{\mu'}U^{(L)}_{\bm\mu \mu'}\sigma_{\mu'}^{(L)}V^{(N-L)\dag}_{\mu'\bm\nu},
\label{SVD}
\end{equation}
where $U^{(L)},V^{(N-L)}$ are unitary $D^L\times D^L$ and $D^{N-L}\times D^{N-L}$ matrices  and $\sigma^{(L)}_\nu>0$ the singular values of $\bm \Gamma^{(L)}$, allows us to obtain from \eqref{Psm} {\it the Schmidt-like diagonal 
$(L,N\!-\!L)$ decomposition} \cite{CRDGP.24} of a general bosonic or fermionic $N$-particle state, 
\begin{equation}
|\Psi_N\rangle={\textstyle\binom{N}{L}^{-1}}\sum_{\mu=1}^{n_{L}} \sigma^{(L)}_\mu A^{(L)\dag}_\mu B^{(N-L)\dag}_\mu|0\rangle\,,\label{ScDcx}
\end{equation}
where $n_L$ is the rank of $\bm \Gamma^{(L)}$ and $A^{(L)\dag}_\mu$, $B^{(N-L)\,\dag}_\nu$ are given by \eqref{15}. Here, $\sigma^{(L)2}_\mu = \binom{N}{L} p_\mu^{(L)}$ with $p_\mu^{(L)}$ the non-zero eigenvalues of ${\bm \rho}^{(L)}$ or equivalently ${\bm \rho}^{(N-L)}$, satisfying $\sum_\mu p_\mu^{(L)} = 1$ while ${\bf U}^{(L)}$ and ${\bf V}^{(N-L)*}$ are the corresponding eigenvector matrices. It can be easily shown that $A_\mu^{(L)}|\Psi\rangle=\sigma^{(L)}_\mu B^{(N-L)\dag}_\mu|0\rangle$ and then the occupied block of Eq. \eqref{MbisA} turns
\begin{eqnarray}
\rho^{\prime(L,N-L)}_{{\mu} {\nu}, {\mu}' {\nu}'} = \sqrt{p_\mu^{(L)} p_{\mu'}^{(L)}} \delta_{\mu\nu} \delta_{\mu'\nu'},
\label{MbisA2}
\end{eqnarray}
being a rank $1$ matrix with $\sum_\mu p^{(L)}_\mu = 1$ as the only non-zero eigenvalue.

Thus, the partial transpose is given by 
\begin{equation}
\rho^{'(L,N-L)T_p}_{\mu \nu, \mu' \nu'} = \sqrt{p_\mu^{(L)} p_{\mu'}^{(L)}} \delta_{\mu\nu'} \delta_{\mu'\nu},
\end{equation}
which has the same form as in the distinguishable case and directly yields Theorem 2.

\subsection{Proof of Theorem 3 \label{SupT3}}

Throughout this proof, we assume $1\leq L\leq N-1$; the cases
$L=0$ and $L=N$ are trivial.

{\it Part A}. We will now prove the following proposition 
\begin{equation}
P_1(n): \ {\rm Tr}\sqrt{{\bm \rho}^{(L)}} \geq \sqrt{\binom{N}{L}},
\label{Renyi12}
\end{equation}
for all $0 \leq N \leq n$, by strong induction on the sp Hilbert space dimension $n$.  The statement is trivial for $n=1$.

First, we can write the state \eqref{stN} as follows:
\begin{equation}
|\Psi_N\rangle = |\psi_N^{n-1}\rangle + c_1^\dag |\phi_{N-1}^{n-1}\rangle,
\label{psidesc}
\end{equation}
where the sp level $|1\rangle = c_1^\dag |0\rangle$ is not occupied in $|\psi_N^{n-1}\rangle$ and $|\phi_{N-1}^{n-1}\rangle$ and 
\begin{equation}
\langle\psi_N^{n-1} |\psi_N^{n-1}\rangle +\langle\phi_{N-1}^{n-1} |\phi_{N-1}^{n-1}\rangle = 1.   
\end{equation}
Thus, equivalently, we can write the matrix ${\bm \Gamma}^{(L)}$ as follows
\begin{equation}
{\bm \Gamma}^{(L)} = 
\begin{pmatrix}
{\bm 0} & {\bm \Gamma}^{(L-1,N-L)}_\phi
\\
{\bm \Gamma}^{(L,N-L-1)}_\phi & \bm \Gamma^{(L,N-L)}_\psi 
\end{pmatrix},
\label{Gammablock}
\end{equation}
where ${\bm \Gamma}^{(L-1,N-L)}_\phi$, ${\bm \Gamma}^{(L,N-L-1)}_\phi$, $\bm \Gamma^{(L,N-L)}_\psi$ are the matrices of coefficients $\Gamma^{(L)}_{1\bm \mu , \bm \nu}$, $\Gamma^{(L)}_{\bm \mu , 1\bm \nu}$ and $\Gamma^{(L)}_{\bm \mu , \bm \nu}$ respectively, such that $1 \notin {\bm \mu}, {\bm \nu}$ (notice that $\Gamma^{(L)}_{1\bm \mu , 1 \bm \nu} = \bm 0$).

Second, since ${\bm \rho}^{(L)} = \binom{N}{L}^{-1}{\bm \Gamma}^{(L)} {\bm \Gamma}^{(L)\dag}$, then
\begin{equation}
{\rm Tr}\sqrt{{\bm \rho}^{(L)}} = \binom{N}{L}^{-\tfrac{1}{2}} \| {\bm \Gamma}^{(L)} \|_1.
\label{relrhogam}
\end{equation}

We shall use the following norm-compression inequality for an arbitrary $2\times2$ block matrix \cite{ZY.20}
\begin{equation}
\left\|
\begin{pmatrix}
{\bf A}_{11} & {\bf A}_{12}\\
{\bf A}_{21}& {\bf A}_{22}
\end{pmatrix}
\right\|_1
\geq
\left\|
\begin{pmatrix}
\|{\bf A}_{11}\|_1 & \|{\bf A}_{12}\|_1
\\
\| {\bf A}_{21} \|_1 & \|{\bf A}_{22} \|_1
\end{pmatrix} \right\|_1,
\label{blockLemma}
\end{equation}
where $\| {\bf A} \|_1 = {\rm Tr}(\sqrt{{\bf A}^\dag {\bf A}})$ and the ${\bf A}_{ij}$ are
compatible matrices. Considering \eqref{Gammablock} this implies
\begin{equation}
\| {\bm \Gamma}^{(L)} \|_1^2 \!\geq\! \|\bm \Gamma^{(L,N\!-\!L)}_\psi \|_1^2 + ( \|{\bm \Gamma}^{(L \!-\!1,N\!-\!L)}_\phi\|_1 + \| {\bm \Gamma}^{(L,N\!-\!L\!-\!1)}_\phi \|_1)^2.
\nonumber
\end{equation}
Thus, using the induction hypothesis,
\begin{subequations}
\begin{eqnarray}
\|\bm \Gamma^{(L,N\!-\!L)}_\psi \|_1 &\geq& \binom{N}{L} \sqrt{\langle\psi_N^{n-1} |\psi_N^{n-1}\rangle}, \\
\|{\bm \Gamma}^{(L \!-\!1,N\!-\!L)}_\phi\|_1 & \geq & \binom{N-1}{L-1} \sqrt{\langle\phi_{N-1}^{n-1} |\phi_{N-1}^{n-1}\rangle}, \\
\|{\bm \Gamma}^{(L,N\!-\!L\!-\!1)}_\phi\|_1 & \geq & \binom{N-1}{L} \sqrt{\langle\phi_{N-1}^{n-1} |\phi_{N-1}^{n-1}\rangle},
\end{eqnarray}
\label{gammapsiphi}
\end{subequations}
and then we arrive at
\begin{equation}
\| {\bm \Gamma}^{(L)} \|_1 \geq \binom{N}{L},
\label{gamlim}
\end{equation}
implying \eqref{Renyi12}.

{\it Part B}. Now, we will prove
\begin{equation}
P_2(n): \ {\rm Tr}\sqrt{{\bm \rho}^{(L)}} = \sqrt{\binom{N}{L}} \!\implies\! |\Psi_N\rangle \ {\rm is \ an \ SD},
\label{unic}
\end{equation}
for all $0 \leq N \leq n$, also by strong induction on $n$.

On the one hand, using Eq. \eqref{psidesc} again, the equality ${\rm Tr}\sqrt{\rho^{(L)}}=\sqrt{\binom{N}{L}}$, together with Eq \eqref{relrhogam}, implies that all inequalities leading from Eq. \eqref{blockLemma}
to \eqref{gamlim} must be saturated. In particular, the inequalities in  \eqref{gammapsiphi} become equalities and hence, by the induction
hypothesis, each nonvanishing state
$|\psi_N^{n-1}\rangle$ and $|\phi_{N-1}^{n-1}\rangle$ must be a SD. Thus, since the sp level $1$ was arbitrary,
$a|\Psi_N\rangle$, whenever nonvanishing, is a SD for any
annihilation operator $a$. The $N=2$ case follows directly from the canonical decomposition of a two-fermion state. In addition, if either component in Eq. \eqref{psidesc} vanishes, the result follows
immediately. We therefore assume $N\geq3$ and both components of \eqref{psidesc} are nonvanishing.

Let $|D_1\rangle=|\psi_N^{n-1}\rangle$ and
$|D_2\rangle=c_1^\dagger|\phi_{N-1}^{n-1}\rangle$, and denote
by $\mathcal S_1$ and $\mathcal S_2$ their corresponding occupied
sp subspaces. We use the elementary fact that the sum of two
nonvanishing $N$-particle SDs is an SD iff $\dim(\mathcal S_1\cap\mathcal S_2) \geq N-1$. 

Suppose, on the contrary, that $\dim(\mathcal S_1\cap\mathcal S_2)\leq N-2$. If $\mathcal S_1\cap\mathcal S_2\neq\{0\}$, we choose $a$ associated with an sp state in $\mathcal S_1\cap\mathcal S_2$. Then both $a|D_1\rangle$ and $a|D_2\rangle$ are nonvanishing, and their occupied subspaces $\mathcal S'_1$ and $\mathcal S'_2$ satisfy $\dim(\mathcal S'_1\cap\mathcal S'_2)\leq N-3$. If instead $\mathcal S_1\cap\mathcal S_2=\{0\}$, we choose $a$ with nonzero projections onto both $\mathcal S_1$ and $\mathcal S_2$;
then both contractions are again nonvanishing and
$\mathcal S'_1\cap\mathcal S'_2=\{0\}$. Hence, in either case,
$a|\Psi_N\rangle$ cannot be an $(N-1)$-particle SD. This contradicts the result above, implying $\dim(\mathcal S_1\cap\mathcal S_2)\geq N-1$ and then $|\Psi_N\rangle$ is a SD.

\subsection{Proof of Theorem 4 \label{SupT4}}

{\it Part A. Generalized occupation measurements}.
By a sp change of basis, we can restrict ourselves to
the Kraus operators $M_r^{(1)}$ of Eq.~\eqref{PFLOK}.
The corresponding postmeasurement states are
$|\Psi_N^r\rangle=M_r^{(1)}|\Psi_N\rangle/\sqrt{p_r}$,
with $p_r=\langle\Psi_N|M_r^{(1)\dag}M_r^{(1)}|\Psi_N\rangle$.
From Eqs.~\eqref{psidesc} and \eqref{Gammablock},
we then obtain
\begin{equation}
\sqrt{p_r}\,{\bm\Gamma}^{(L)}_r=
\begin{pmatrix}
{\bm 0}&
\alpha_r{\bm\Gamma}^{(L-1,N-L)}_\phi\\
\alpha_r{\bm\Gamma}^{(L,N-L-1)}_\phi&
\beta_r{\bm\Gamma}^{(L,N-L)}_\psi
\end{pmatrix}.
\label{PFLOBlock}
\end{equation}

We shall use the following matrix inequality:
for arbitrary compatible blocks
${\bf A}_{12},{\bf A}_{21},{\bf A}_{22}$
and coefficients $\alpha_r,\beta_r$ satisfying the
completeness conditions of Eq.~\eqref{PFLOK},
\begin{equation}
\sum_r\left\|
\begin{pmatrix}
{\bm 0}&\alpha_r{\bf A}_{12}\\
\alpha_r{\bf A}_{21}&\beta_r{\bf A}_{22}
\end{pmatrix}
\right\|_1^2
\leq
\left\|
\begin{pmatrix}
{\bm 0}&{\bf A}_{12}\\
{\bf A}_{21}&{\bf A}_{22}
\end{pmatrix}
\right\|_1^2.
\label{PFLOlemma}
\end{equation}

To prove Eq.~\eqref{PFLOlemma}, denote the matrices
on its left and right by ${\bf A}^r$ and ${\bf A}$,
respectively. By trace-norm duality, there exist
contractions
\[
{\bf B}^r=
\begin{pmatrix}
*&{\bf B}^r_{12}\\
{\bf B}^r_{21}&{\bf B}^r_{22}
\end{pmatrix}
\]
such that ${\rm Tr}({\bf B}^{r\dagger}{\bf A}^r)
=\|{\bf A}^r\|_1$.
For any $t_r\geq0$ satisfying $\sum_r t_r^2=1$,
consider the block matrix
\[
{\bf B}=
\begin{pmatrix}
*&\sum_r t_r\alpha_r^*{\bf B}^r_{12}\\
\sum_r t_r\alpha_r^*{\bf B}^r_{21}&
\sum_r t_r\beta_r^*{\bf B}^r_{22}
\end{pmatrix}.
\]
By Cauchy--Schwarz and the completeness conditions
of Eq.~\eqref{PFLOK}, its bottom block row and
right block column are contractions. Hence, by
Parrott's completion theorem \cite{P.78}, its
upper-left block can be chosen such that
${\bf B}$ is a contraction.
Since ${\bf A}_{11}={\bm 0}$,
trace-norm duality implies
\[
\sum_r t_r\|{\bf A}^r\|_1
={\rm Tr}({\bf B}^\dag{\bf A})
\leq\|{\bf A}\|_1.
\]
Maximizing over $t_r$ yields Eq.~\eqref{PFLOlemma}.

Applying Eq.~\eqref{PFLOlemma} to
Eqs.~\eqref{Gammablock} and \eqref{PFLOBlock},
we obtain
\begin{equation}
\|{\bm\Gamma}^{(L)}\|_1^2
\geq
\sum_r p_r\|{\bm\Gamma}^{(L)}_r\|_1^2.
\label{PFLOtrace}
\end{equation}
Hence, Eqs.~\eqref{negpur} and \eqref{relrhogam}, together with $\sum_r p_r=1$, directly imply
Eq.~\eqref{negPFLO}. Since the negativity is invariant under sp unitary transformations, this result extends to arbitrary adaptive sequences of generalized occupation
measurements and passive sp unitaries.

{\it Part B. General PFLO protocols}.
We now consider the addition of SD ancillas and
the discarding of modes.
Without loss of generality, all ancillary modes
can be introduced at the beginning of the protocol,
and all discarded modes can be retained as spectators
until the end, when their occupations are resolved
before tracing them out.
Let $k$ denote the total number of occupied
ancillary orbitals.

At each measurement, the preceding passive sp
unitary can be absorbed into the choice of the
measured orbital. Its projections onto the system,
occupied ancillary and empty ancillary subspaces
define at most three orthogonal sp directions,
which we label $1$, $n+1$ and $n+2$, respectively. Since the remaining ancillary orbitals are spectators, it suffices to consider the action of the measurement
on the state $|\Psi'_{N+1}\rangle
=c_{n+1}^\dag|\Psi_N\rangle$. Using Eq.~\eqref{psidesc}, we need only examine
its action on $c_{n+1}^\dag|0\rangle$ and
$c_{n+1}^\dag c_1^\dag|0\rangle$. If necessary, additional occupied or empty spectator orbitals can be included to complete these directions.

Consider first a generalized occupation measurement
of the form \eqref{PFLOK} with $\beta_r\neq0$.
Its action on any Slater determinant is equivalent,
up to the overall factor $\beta_r$, to applying
the same sp linear transformation to each occupied
orbital, multiplying the component along the
measured orbital by $\alpha_r/\beta_r$ and leaving
its orthogonal complement unchanged.
Consequently, the images of $c_{n+1}^\dag|0\rangle$
and $c_{n+1}^\dag c_1^\dag|0\rangle$ share a common
occupied orbital whenever both are nonzero.
The same property holds for $\beta_r=0$ by
continuity.

The resulting one- and two-particle states can
therefore be written as
$\beta'_r c_{(n+1)_r}^\dag|0\rangle$ and
$\alpha'_r c_{(n+1)_r}^\dag c_{1_r}^\dag|0\rangle$,
respectively, with orthonormal orbitals labeled
$(n+1)_r$ and $1_r$.
If either state vanishes, the remaining orbitals
can be completed arbitrarily.
Completeness of the original measurement ensures
that the coefficients $\alpha'_r,\beta'_r$ satisfy
the conditions of Eq.~\eqref{PFLOK}.
A conditional passive sp unitary mapping
$(n+1)_r,1_r$ onto $n+1,1$, respectively,
therefore restores the ancillary SD and induces
a generalized occupation measurement of the form
\eqref{PFLOK} on the effective $N$-particle state.

Iterating this argument, each refined conditional state of the enlarged system is passively equivalent to a product of a $k$-particle SD and an effective $N$-particle state $|\widetilde\Psi_N^r\rangle$. The latter states consequently satisfy Eq.~\eqref{negPFLO}, as established in Part A.

It remains to relate their negativities to those
of the physical output states. The coefficient matrix of $|\Psi'_{N+1}\rangle$ has the block structure \eqref{Gammablock}, with orbital $n+1$ playing the role of orbital $1$ and a vanishing bottom-right block. Hence,
\begin{equation}
\|{\bm\Gamma}^{(L)}(\Psi'_{N+1})\|_1
\!=\! \|{\bm\Gamma}^{(L-1)}(\Psi_N)\|_1 \!+\!
\|{\bm\Gamma}^{(L)}(\Psi_N)\|_1.
\label{PFLOancilla}
\end{equation}
Here the endpoint norms are unity and the
out-of-range terms vanish. By iterating Eq.~\eqref{PFLOancilla}, the addition of $k$ occupied ancillary orbitals convolves the sequence of trace norms with the binomial coefficients $\binom{k}{j}$, whereas the addition of empty orbitals leaves these norms unchanged.

For each refined conditional output $|\Psi_N^r\rangle$ having $N$ particles, the discarded modes contain precisely $k$ particles in a SD. The physical and effective representations of the enlarged state are related by a passive sp unitary. Therefore, Eq.~\eqref{PFLOancilla} implies
\begin{equation}
\!\!\sum_{j=0}^{L}\binom{k}{j}
\|{\bm\Gamma}^{(L-j)}(\widetilde\Psi_N^r)\|_1
=\sum_{j=0}^{L}\binom{k}{j}
\|{\bm\Gamma}^{(L-j)}(\Psi_N^r)\|_1.
\end{equation}
Starting from $L=0$ and proceeding recursively,
we obtain $ \|{\bm\Gamma}^{(L)}(\widetilde\Psi_N^r)\|_1
= \|{\bm\Gamma}^{(L)}(\Psi_N^r)\|_1$ for all $L$. Equations~\eqref{negpur} and \eqref{relrhogam}  then imply that the corresponding negativities coincide, proving Eq.~\eqref{negPFLO} for arbitrary PFLO protocols preserving $N$.

Finally, for protocols allowing changes in particle number, we subtract the SD minimum \eqref{negmin} from the negativity inequality for the effective $N$-particle states and retain only the terms associated with physical $N$-particle outputs. Since all contributions to the shifted negativity are nonnegative by Theorem 3, the resulting inequality holds with the original probabilities $p_r$, completing the proof.
\end{document}